\documentclass[11pt,a4paper]{article}
\usepackage[T1]{fontenc}
\usepackage[utf8]{inputenc}
\usepackage{lmodern}
\usepackage[margin=2.5cm]{geometry}
\usepackage[numbers,sort&compress]{natbib}
\usepackage{authblk}
\usepackage{url}

\usepackage{amsmath,amssymb,amsthm}
\usepackage{graphicx}
\usepackage{booktabs}
\usepackage{algorithm}
\usepackage{algpseudocode}
\usepackage[hidelinks]{hyperref}

\newtheorem{definition}{Definition}

\newtheorem{proposition}{Proposition}
\newtheorem{theorem}{Theorem}
\newtheorem{corollary}{Corollary}
\theoremstyle{remark}
\newtheorem{remark}{Remark}

\newcommand{\R}{\mathbb{R}}
\newcommand{\A}{\tilde{A}}
\newcommand{\W}{\mathcal{W}}
\newcommand{\TM}{T_{\mathbf{M}}}
\newcommand{\TP}{T_{\mathbf{P}}}

\newcommand{\rfigure}[2][width=\textwidth]{\includegraphics[#1]{#2}}

\begin{document}

\title{Exact fuzzy centrality in directed fuzzy social networks: $\alpha$-cuts by monotonicity and possibilistic rankings of actors}
\author[1,2]{Annamaria Porreca}
\author[3]{Fabrizio Maturo\thanks{Corresponding author: \texttt{fabrizio.maturo@unimercatorum.it}. ORCID: 0000-0002-2362-4970.}}
\affil[1]{Department for the Promotion of Human Science and Quality of Life, San Raffaele University, Rome, Italy}
\affil[2]{Clinical and Molecular Epidemiology, IRCCS San Raffaele Roma, Via di Val Cannuta 247, 00166 Rome, Italy}
\affil[3]{Faculty of Technological and Innovation Sciences, Department of Economics, Statistics and Business, Universitas Mercatorum, Piazza Mattei 10, 00186 Rome, Italy}
\date{}
\maketitle

\begin{abstract}
Fuzzy Social Network Analysis (FSNA) represents the ties of a network by fuzzy numbers, so that the vagueness of subjective or imprecise relations between actors is kept in the analysis. In directed FSNA each tie is a triangular fuzzy number, and centrality indices, which measure the position of each actor in the network, become fuzzy numbers as well. Previous work applied the crisp formula separately to the lowest, the most plausible and the highest value of the ties, and based best paths and rankings on the centre of gravity of the fuzzy numbers. We show that these computations do not in general coincide with the fuzzy extension of the index and propose an exact computation. For centrality indices that never decrease when a tie becomes stronger, such as strength, closeness and Katz centrality, the lowest and highest possible centrality of an actor are obtained by setting all ties to their lowest or highest values, so two standard computations per level of uncertainty suffice; betweenness and eigenvector centrality do not have this property. Actors are compared through possibility and necessity degrees, and an ordering is certified when it holds for every network compatible with the data. In simulations, certified orderings were wrong in at most 0.5\% of cases, only when some true tie values fell outside the ranges given by the data, and the errors of the centre-of-gravity ranking concentrated on pairs that could not be certified. An application to the collaboration networks of two university departments illustrates the method.
\end{abstract}

\noindent\textbf{Keywords:} Fuzzy social network analysis; Triangular fuzzy numbers; Fuzzy centrality; Extension principle; Possibility theory; Ranking of fuzzy numbers; Triangular norms.

\section{Introduction}\label{sec:intro}

Centrality indices describe the position of actors in a social network \cite{freeman1979,wasserman1994}, and their weighted versions take the strength of the ties into account \cite{barrat2004,opsahl2010}. When the strength of the ties is imprecise, for instance because it derives from subjective assessments, Porreca et al.\ \cite{porreca2025} proposed a framework, Fuzzy Social Network Analysis (FSNA), in which each directed tie is represented by a triangular fuzzy number (TFN), and defined fuzzy degree, betweenness and closeness centrality. In their computation the crisp formula is applied to the three parameters of the TFNs, intermediate choices such as the best path between two actors are made by ranking TFNs through their centre of gravity (CoG), and actors are ranked by the CoG of their fuzzy centrality. A different line of work treats the existence of a tie, rather than its strength, as uncertain: Zareie and Sakellariou \cite{zareie2023} model the truth degree of each edge with a fuzzy variable, define the centrality of a node as a fuzzy relation over its possible values, extend degree, h-index and k-shell to this setting and rank nodes from the resulting truth degrees. In that framework uncertainty concerns whether an edge exists; here every observed tie exists and its strength is a TFN, and the question is how a centrality index propagates the vagueness of the strengths. Interval-weighted networks are a related setting: Alves et al.\ \cite{alves2022} generalize degree, flow closeness and flow betweenness to ties given by closed intervals, using interval arithmetic and an order relation between intervals. Each $\alpha$-cut of a fuzzy network is such a network, and for monotone indices the results below give the exact range of the index over it. Later work on directed fuzzy social networks \cite{zuo2025} has retained the selection of best paths by ranking TFNs through their centroid.

Two questions remain open. The first is whether the fuzzy number obtained in this way is the fuzzy centrality prescribed by the extension principle \cite{zadeh1965,dubois1978}, i.e.\ the set of values the index can take when each tie ranges over its fuzzy number. The second is how to compare actors without reducing their fuzzy centralities to a single number, so that the comparison keeps the information on how certain an ordering is.

This paper answers both questions for a broad class of indices. Our contributions are as follows. (i) We show that if a centrality index is continuous and non-decreasing in every tie weight, the $\alpha$-cuts of its extension are obtained exactly from two crisp evaluations, at the lower and at the upper endpoints of the $\alpha$-cuts of all ties (Theorem~\ref{thm:exact}). The result is an application of known properties of the extension principle for continuous functions that are monotone in each argument \cite{dubois1978,nguyen1978}; what it requires in the network setting is the identification of the indices that satisfy the conditions. (ii) We show that the class contains strength, ordered weighted averages of the ties as in the FTOWA degree of \cite{porreca2025}, closeness based on best paths or on any continuous t-norm \cite{klement2000}, Katz centrality \cite{katz1953} and the spectral radius, while betweenness and eigenvector centrality are not monotone. (iii) We show that the triangle built on the endpoints, $(c(L),c(M),c(R))$, is exact at the support and at the core and, for nonlinear indices, only approximate at intermediate levels, and that the computations of \cite{porreca2025}, which order ties and select paths by CoG, may differ from the extension even at the support and at the core. (iv) We compare actors through the possibility and necessity of the statement ``actor $i$ is more central than actor $j$'' \cite{dubois1983}, computed jointly over the ties; we show that the comparison of the marginal fuzzy centralities is exact for strength and gives bounds for the other indices, and that orderings certified by strictly separated $\alpha$-cuts hold for every compatible network, while a necessity equal to one does not by itself guarantee a strict ordering. (v) We assess the procedure in a simulation study and apply it to the collaboration networks of two university departments.

Section~\ref{sec:method} presents the methodology, Section~\ref{sec:sim} the simulation study and Section~\ref{sec:real} the application. Section~\ref{sec:disc} concludes. Proofs are in \ref{app:proofs}.

\section{Methodology}\label{sec:method}

\subsection{Centrality in fuzzy social network analysis}\label{sec:fsna}

Fuzzy Social Network Analysis (FSNA) \cite{porreca2025} describes a directed network on $n$ actors by a matrix of TFNs $\A=(\A_{kl})$, where $\A_{kl}$, with support in $[0,1]$, is the strength of the tie from $k$ to $l$ and the null fuzzy number $(0,0,0)$ denotes the absence of a tie. Centrality indices, which describe the position of an actor in the network \cite{freeman1979,wasserman1994}, are then defined as fuzzy numbers.

The fuzzy in-degree of an actor is an ordered weighted average \cite{yager1988} of the TFNs of the ties it receives, and the fuzzy out-degree of those it sends, computed with TFN arithmetic after ranking the ties by their centre of gravity; with equal weights it is the average strength of the incoming or outgoing ties. In \cite{porreca2025} these indices are denoted by $\tilde D^{in}(v_i)$ and $\tilde D^{out}(v_i)$, and the closeness indices below by $\tilde C^{in,s}_{v_i}$ and $\tilde C^{out,s}_{v_i}$; since our results hold for a class of indices, we write $\tilde c_i$ for the fuzzy centrality of actor $i$ under a generic index.

Closeness and betweenness rest on the notion of best path, which replaces the shortest path of classical network analysis \cite{freeman1977}: since ties differ in strength, an indirect path through strong ties may connect two actors better than a weak direct tie. In \cite{porreca2025} a path is evaluated by its weakest tie, and the best path from $k$ to $l$ is the path whose weakest tie is the strongest, with ties and paths compared through their centre of gravity. The fuzzy in-closeness of an actor is the average of the TFN strengths of the best paths that reach it from the other actors, with at most $s$ steps, and measures how easily the actor is reached; the fuzzy out-closeness is defined in the same way from the best paths that start from the actor. The fuzzy betweenness of an actor is the proportion of best paths between other actors that pass through it, and is a crisp number.

The extension principle of Section~\ref{sec:framework} applies to the crisp counterparts of these indices, that is, to the indices computed on a network with crisp tie weights $W_{kl}\in[0,1]$. For in-degree with equal weights the crisp counterpart is the in-strength $\frac1{n-1}\sum_kW_{ki}$ \cite{barrat2004,opsahl2010}. For closeness, the strength of a path is a t-norm of the strengths of its ties, that is, an associative, commutative and non-decreasing operation on $[0,1]$ with neutral element $1$ \cite{klement2000}; the minimum $\TM(a,b)=\min(a,b)$ gives the weakest-tie evaluation of \cite{porreca2025}, and the product $\TP(a,b)=ab$ makes a path weaker as it becomes longer. We also consider Katz centrality \cite{katz1953}, which is not part of \cite{porreca2025}: it counts all walks that reach an actor, weighting a walk of length $\ell$ by $\beta^\ell$ times the product of its tie strengths, so that short and strong connections count more than long and weak ones. Finally, eigenvector centrality \cite{bonacich1972} assigns to each actor a score proportional to the sum of the scores of the actors connected to it, weighted by the strength of the ties.

\subsection{Setting and notation}\label{sec:framework}

Let $V=\{v_1,\dots,v_n\}$ be a set of actors. A directed fuzzy social network (DFSN) \cite{porreca2025} is a pair $\tilde G=(V,\A)$ with $\A=(\A_{ij})$ an $n\times n$ matrix of TFNs $\A_{ij}=(l_{ij},m_{ij},r_{ij})$, $0\le l_{ij}\le m_{ij}\le r_{ij}\le1$ for $i\ne j$; the null fuzzy number $(0,0,0)$ denotes the absence of a tie. We write $L=(l_{ij})$, $M=(m_{ij})$, $R=(r_{ij})$. In the notation of \cite{porreca2025}, where the network is denoted by $\tilde G_{dir}=(V,\A_{dir})$ and a TFN by $(a_l,a_m,a_r)$, we drop the subscript and write $l_{ij},m_{ij},r_{ij}$ for the left endpoint, the core and the right endpoint of $\A_{ij}$. The $\alpha$-cut of a tie is $[\A_{ij}]_\alpha=[W^L_{\alpha,ij},W^U_{\alpha,ij}]$ with
\begin{equation}\label{eq:cut}
W^L_\alpha=L+\alpha(M-L),\qquad W^U_\alpha=R-\alpha(R-M),\qquad \alpha\in[0,1],
\end{equation}
where for $\alpha=0$ we take the closure of the support. The networks compatible with the ties at level $\alpha$ form the box
\begin{equation}\label{eq:box}
\W_\alpha=\{W\in[0,1]^{n\times n}: W^L_\alpha\le W\le W^U_\alpha \text{ entrywise}\},
\end{equation}
and the boxes are nested, $\W_{\alpha'}\subseteq\W_\alpha$ for $\alpha\le\alpha'$, with $\W_1=\{M\}$.

A centrality index is a map $c:[0,1]^{n\times n}\to\R^n$, $c(W)=(c_1(W),\dots,c_n(W))$. Its fuzzy extension is defined by the extension principle \cite{zadeh1965,dubois1978}: the fuzzy centrality of actor $i$ has membership
\begin{equation}\label{eq:ext}
\mu_{\tilde c_i}(y)=\sup\Big\{\min_{k\ne l}\mu_{\A_{kl}}(W_{kl}) : c_i(W)=y\Big\},
\end{equation}
which treats the ties as non-interactive. For a continuous index, $[\tilde c_i]_\alpha=c_i(\W_\alpha)$ for $\alpha\in(0,1]$ \cite{nguyen1978}. We read each TFN as a possibility distribution on the ill-known strength of a crisp tie; this epistemic reading underlies the possibility and necessity degrees of Section~\ref{sec:proposed} and the coverage criterion of Section~\ref{sec:sim}.

\subsection{Motivation}\label{sec:motivation}

Two features of the computations described in Section~\ref{sec:fsna} motivate the present work. First, applying a nonlinear index to $L$, $M$ and $R$ separately and joining the three values into a TFN is not the extension \eqref{eq:ext} at intermediate levels of $\alpha$, and when intermediate choices are made by CoG the selected path depends on the ranking device rather than on the fuzzy ties. Second, ranking actors by the CoG of their fuzzy centralities discards the information on whether an ordering is supported by all compatible networks or only by some of them. A Monte Carlo exploration of $\W_\alpha$ is a natural alternative, but it only returns an inner approximation of the $\alpha$-cuts, which may miss the extreme values. The results below show that for monotone indices neither approximation is needed.

\subsection{Proposed method}\label{sec:proposed}

\subsubsection{Exact $\alpha$-cuts of monotone indices}

\begin{definition}\label{def:isotone}
A centrality index $c$ is \emph{isotone} on a box $\mathcal D\supseteq\W_0$ if each $c_i$ is continuous on $\mathcal D$ and non-decreasing on $\mathcal D$ in each tie weight $W_{kl}$, $k\ne l$.
\end{definition}

\begin{theorem}\label{thm:exact}
If $c$ is isotone on a box containing $\W_0$, then for every actor $i$ and every $\alpha\in[0,1]$
\begin{equation}\label{eq:exact}
[\tilde c_i]_\alpha=\big[\,c_i(W^L_\alpha),\ c_i(W^U_\alpha)\,\big].
\end{equation}
More generally, if $c_i$ is continuous and, for each tie, either non-decreasing or non-increasing in it, the bounds are attained at the corners of $\W_\alpha$ that take, for each tie, the endpoint that minimizes or maximizes $c_i$. Each $\tilde c_i$ is a fuzzy number.
\end{theorem}

The theorem has three practical consequences. The fuzzy centralities of all actors at all levels follow from $2G$ evaluations of the crisp index on a grid of $G$ levels. The two extreme networks $W^L_\alpha$ and $W^U_\alpha$ are the same for all actors. And no ranking device is involved in the computation. The same monotonicity argument underlies the evaluation of monotone functions over boxes in interval analysis \cite{moore2009}.

\begin{proposition}\label{prop:class}
The following indices are isotone.
\begin{itemize}
\item[(a)] In- and out-strength, $c_i(W)=\frac1{n-1}\sum_{k}W_{ki}$ and $\frac1{n-1}\sum_kW_{ik}$, and their sum.
\item[(b)] Ordered weighted averages \cite{yager1988} of the incoming or outgoing ties, $c_i(W)=\sum_h w_h W_{(h)i}$ with $W_{(1)i}\ge W_{(2)i}\ge\dots$ and fixed non-negative weights. This is the crisp counterpart of the FTOWA degree of \cite{porreca2025}, which orders the TFN ties by their CoG and combines them with TFN arithmetic; the two coincide when the weights are equal, as in the application of \cite{porreca2025}, and in general differ (Section~\ref{sec:properties}).
\item[(c)] $T$-closeness: for a continuous t-norm $T$, let $C_T$ be the max-$T$ transitive closure of $W$, i.e.\ $C_T(k,i)$ is the largest $T$-strength of a directed path from $k$ to $i$ (for $T=\TM$, $C_T$ is the crisp counterpart of the directed fuzzy connected intensity matrix of \cite{porreca2025}, in which the intensity of a path is its weakest tie and the connected intensity is the maximum over paths); then in-closeness $c_i(W)=\frac1{n-1}\sum_{k\ne i}C_T(k,i)$ and out-closeness $\frac1{n-1}\sum_{k\ne i}C_T(i,k)$ are isotone. For $T=\TM$ these are, up to the normalizing constant, the crisp counterparts of the best-path closeness indices of \cite{porreca2025}, in which the weakest tie of a path and the best path are identified by CoG (Section~\ref{sec:properties}); the same holds when paths are restricted to at most $s$ steps.
\item[(d)] Katz centrality \cite{katz1953}, $c_i(W)=\frac1{n-1}\sum_k\big[(I-\beta W)^{-1}-I\big]_{ki}$, on the box $\W_0$, provided $0<\beta<1/\rho(R)$, where $\rho$ denotes the spectral radius; the sum includes $k=i$, i.e.\ the closed walks, and $n-1$ is only a normalizing constant.
\item[(e)] The spectral radius $\rho(W)$, a network-level index.
\end{itemize}
\end{proposition}

\begin{remark}\label{rem:nonmono}
Betweenness and eigenvector centrality are not isotone. Consider actors $i,k,j$ with ties $W_{ik}=W_{kj}=0.8$ and $W_{ij}=0.5$: the best path from $i$ to $j$ goes through $k$, and $k$ has positive best-path betweenness; raising $W_{ij}$ to $0.9$ makes the direct tie the best path, and the betweenness of $k$ drops to zero. For eigenvector centrality normalized to sum one, in the symmetric network with $W_{12}=W_{13}=1$ and $W_{23}=\varepsilon$, the centrality of actor 1 is $0.406$, $0.372$ and $0.341$ for $\varepsilon=0.1$, $0.5$ and $0.9$: it decreases when a tie not involving actor 1 increases. For such indices the bounds of the $\alpha$-cuts require a global optimization over $\W_\alpha$; Monte Carlo exploration gives only inner approximations.
\end{remark}

\begin{corollary}[Triangular approximation]\label{cor:tri}
Let $c$ be isotone and let $\tilde c^{\triangle}_i$ be the TFN $(c_i(L),c_i(M),c_i(R))$. Then $[\tilde c^{\triangle}_i]_\alpha=[\tilde c_i]_\alpha$ for $\alpha\in\{0,1\}$. If $c_i$ is affine on $\W_0$, as for strength in Proposition~\ref{prop:class}(a), the equality holds for all $\alpha$; otherwise $\tilde c_i$ is in general not triangular.
\end{corollary}

Ordered weighted averages are isotone but not affine: the order of the ties of an actor can change along $W^L_\alpha$ or $W^U_\alpha$, and $c_i(W^L_\alpha)$ is then piecewise linear in $\alpha$. The triangular approximation is exact for them when the weights are equal (the arithmetic mean, i.e.\ strength) or when the order of the ties of each actor is the same at all levels, and in general only at $\alpha\in\{0,1\}$; their exact $\alpha$-cuts are always given by \eqref{eq:exact}.

\begin{proposition}[Coverage]\label{prop:cover}
Let $W^\ast$ be any crisp network with $W^\ast\in\W_\alpha$, for instance a latent network whose ties lie in the supports of the reported TFNs ($\alpha=0$). Then $c_i(W^\ast)\in[\tilde c_i]_\alpha$ for every continuous index and every actor. For isotone indices the guaranteed interval is \eqref{eq:exact}; for a Monte Carlo inner approximation no such guarantee holds.
\end{proposition}

\subsubsection{Possibilistic comparison of actors}

Comparing two actors requires their joint behaviour, because $\tilde c_i$ and $\tilde c_j$ are functions of the same ties.

\begin{definition}\label{def:poss}
For actors $i\ne j$, the possibility that $i$ is at least as central as $j$ and the necessity that $i$ is more central than $j$ are
\begin{align}
\Pi(i\succeq j)&=\sup\{\alpha\in[0,1]:\ \exists\,W\in\W_\alpha \text{ with } c_i(W)\ge c_j(W)\},\label{eq:Pi}\\
N(i\succ j)&=1-\Pi(j\succeq i),\label{eq:N}
\end{align}
with $\sup\emptyset=0$. The fuzzy set of the most central actor has membership $\mu_{\mathrm{top}}(i)=\sup\{\alpha:\exists\,W\in\W_\alpha \text{ with } c_i(W)\ge c_j(W)\ \forall j\}$.
\end{definition}

Definition~\ref{def:poss} applies the extension principle to the statement $c_i(W)\ge c_j(W)$, i.e.\ to the indicator of that statement, in the spirit of the possibilistic ranking of fuzzy numbers of Dubois and Prade \cite{dubois1983}. At $\alpha=1$ the box is $\{M\}$, so $\max\{\Pi(i\succeq j),\Pi(j\succeq i)\}=1$, and the ordering of the cores always has possibility one. The marginal versions replace the joint condition with a comparison of the $\alpha$-cuts:
\begin{equation}\label{eq:marg}
\Pi_m(i\succeq j)=\sup\{\alpha:\ \overline c_i(\alpha)\ge\underline c_j(\alpha)\},\qquad N_m(i\succ j)=1-\Pi_m(j\succeq i),
\end{equation}
where $[\underline c_i(\alpha),\overline c_i(\alpha)]=[\tilde c_i]_\alpha$; $\mu_{\mathrm{top},m}(i)$ is defined analogously with $\overline c_i(\alpha)\ge\max_{j\ne i}\underline c_j(\alpha)$.

\begin{proposition}\label{prop:rank}
For any continuous index, $\Pi\le\Pi_m$, $N\ge N_m$ and $\mu_{\mathrm{top}}\le\mu_{\mathrm{top},m}$. If $c_i$ and $c_j$ depend on disjoint sets of ties, the joint and marginal quantities coincide; in particular they coincide for in- and out-strength and for ordered weighted averages of the incoming or of the outgoing ties, for all pairs and for $\mu_{\mathrm{top}}$. Moreover, if $\underline c_i(\alpha)>\overline c_j(\alpha)$, then $c_i(W)>c_j(W)$ for every $W\in\W_\alpha$ and $N(i\succ j)\ge1-\alpha$.
\end{proposition}

The last statement defines certified orderings: we say that the ordering $i\succ j$ is \emph{certified} if the $0$-cuts are strictly separated, $\underline c_i(0)>\overline c_j(0)$. Then $c_i(W)>c_j(W)$ for every network compatible with the supports of the ties and, by Proposition~\ref{prop:cover}, for any latent network whose ties lie in the supports; moreover $N_m(i\succ j)=N(i\succ j)=1$. The converse does not hold. Since the cuts are nested, $N_m(i\succ j)=1$ means $\underline c_i(\alpha)>\overline c_j(\alpha)$ for every $\alpha>0$, which is compatible with $\underline c_i(0)=\overline c_j(0)$: the $0$-cuts may touch at one endpoint, and a compatible network with $c_i(W)=c_j(W)$ then exists. A necessity equal to one therefore guarantees a strict ordering on the networks of every positive level, and only a weak ordering on the closed support. Similarly, we say that $i\succ j$ is certified at level $\alpha$ if $\underline c_i(\alpha)>\overline c_j(\alpha)$, which implies $N(i\succ j)\ge1-\alpha$. For closeness and Katz centrality, in which the indices of different actors depend on common ties, $N_m$ is conservative and $\Pi_m$, $\mu_{\mathrm{top},m}$ are upper bounds of the joint quantities.

\begin{remark}\label{rem:cog}
If $\underline c_i(0)>\overline c_j(0)$, every parameter of the triangle $(c_i(L),c_i(M),c_i(R))$ exceeds every parameter of $(c_j(L),c_j(M),c_j(R))$, because the $0$-cuts of the triangles and of the exact fuzzy centralities coincide (Corollary~\ref{cor:tri}). Hence the CoG of the triangle ranks $i$ above $j$. Certification does not correct the CoG on the certified pairs; it identifies the pairs on which a ranking is supported by every compatible network.
\end{remark}

\subsection{Algorithm}\label{sec:algorithm}

\begin{algorithm}[htbp]
\caption{Exact fuzzy centrality and possibilistic ranking}\label{alg:exact}
\begin{algorithmic}[1]
\Require TFN matrices $L,M,R$; isotone index $c$; grid $0=\alpha_1<\dots<\alpha_G=1$
\For{$g=1,\dots,G$}
  \State $\underline c(\alpha_g)\gets c\big(L+\alpha_g(M-L)\big)$, \quad $\overline c(\alpha_g)\gets c\big(R-\alpha_g(R-M)\big)$
\EndFor
\For{each ordered pair $(i,j)$}
  \State $D_{ij}(\alpha_g)\gets\overline c_i(\alpha_g)-\underline c_j(\alpha_g)$, non-increasing in $g$
  \State $\Pi_m(i\succeq j)\gets$ zero of $D_{ij}$, bracketed by the last level with $D_{ij}\ge0$ and the first with $D_{ij}<0$: linear interpolation for affine indices, bisection on $\alpha$ within the bracket otherwise, with the exact cuts computed at each trial level ($0$ if $D_{ij}(0)<0$, $1$ if $D_{ij}(1)\ge0$)
\EndFor
\State $N_m(i\succ j)\gets1-\Pi_m(j\succeq i)$; certified orderings: $\underline c_i(0)>\overline c_j(0)$
\State $\mu_{\mathrm{top},m}(i)\gets\min_{j\ne i}\Pi_m(i\succeq j)$
\State \Return $\alpha$-cuts, $\Pi_m$, $N_m$, $\mu_{\mathrm{top},m}$
\end{algorithmic}
\end{algorithm}

For strength the endpoints of the cuts are affine in $\alpha$, so $D_{ij}$ is affine and the interpolation gives the exact suprema in \eqref{eq:marg}; for the other indices $D_{ij}$ is not affine, and the supremum, which lies between two consecutive grid levels, is located by bisection on $\alpha$, because the exact cuts can be computed at any level with two evaluations of the crisp index. We use a tolerance of $10^{-4}$ and return the last level with $D_{ij}\ge0$, so that a value equal to a grid level, in particular $1$, is returned only if the condition holds at that level. Taking instead the largest grid level with $D_{ij}\ge0$ would underestimate $\Pi_m$ and overestimate $N_m$: when the endpoints cross between $\alpha=0$ and the first positive level, it returns $N_m=1$ for an ordering that is not certified. Because every $D_{ij}$ is non-increasing, $\sup\{\alpha:\overline c_i(\alpha)\ge\underline c_j(\alpha)\ \forall j\ne i\}=\min_{j\ne i}\Pi_m(i\succeq j)$, which gives $\mu_{\mathrm{top},m}$ without a further search. Certification uses only the $0$-cuts and does not depend on the grid.

\subsection{Properties}\label{sec:properties}

\paragraph{Cost} For $G$ levels the $\alpha$-cuts need $2G$ evaluations of the crisp index; for the nonlinear indices the bisection adds at most $2\lceil\log_2(\Delta/\varepsilon)\rceil$ evaluations for each pair, with grid step $\Delta$ and tolerance $\varepsilon$ ($18$ for $\Delta=0.05$ and $\varepsilon=10^{-4}$), and fewer when trial levels are shared across pairs. For $T$-closeness each evaluation is a max-$T$ closure, $O(n^3)$ by the Floyd recursion \cite{floyd1962,carre1971}; for Katz centrality it is a linear system.

\paragraph{Reductions} With crisp ties the $\alpha$-cuts reduce to the crisp index, $\Pi$ and $N$ take values in $\{0,1\}$ and the procedure reduces to the crisp ranking.

\paragraph{Relation with the original indices} The triangle $(c(L),c(M),c(R))$ coincides with the extension at the support and at the core (Corollary~\ref{cor:tri}). The computations of \cite{porreca2025} do not always produce this triangle, for two reasons. First, the strength of a path is the TFN of its weakest tie, identified by CoG, rather than the minimum taken separately on the left endpoints, the cores and the right endpoints: for a path with ties $(0.1,0.5,0.9)$ and $(0.3,0.45,0.5)$ it is $(0.3,0.45,0.5)$, whereas the extension of the minimum is $(0.1,0.45,0.5)$. Second, the best path is selected by CoG: for two alternative paths with strengths $(0,0.2,1)$ and $(0.3,0.31,0.32)$ the CoG selects the first, whereas the extension of the best-path strength is $(0.3,0.31,1)$ at the support and at the core. Ordered weighted averages of the ties with unequal weights are affected in the same way, since the ties are ordered by CoG. The fuzzy in-degree with equal weights used in \cite{porreca2025} is strength and is exact; with crisp ties all these computations reduce to the crisp indices. In the rest of the paper the triangle on the endpoints is the comparator: it is exact at $\alpha\in\{0,1\}$, which the CoG-based computations are not in general.

\section{Simulation study}\label{sec:sim}

\subsection{Simulation design}\label{sec:simdesign}

Directed networks are generated with tie probability $p\in\{0.10,0.30\}$ and $n\in\{30,60\}$ actors. Existing ties have latent strength $w^\ast_{ij}=\mathrm{logit}^{-1}(a_i+b_j+e_{ij})$, with receiver effects $b_j\sim N(0,1)$, sender effects $a_i\sim N(0,0.5^2)$ and tie effects $e_{ij}\sim N(0,0.5^2)$, so that actors differ in centrality. Ties are reported with noise: with probability $0.30$ a tie has noise standard deviation $\sigma_{ij}=0.20$ and otherwise $0.05$. The reported core is $m_{ij}=\min\{1,\max(0.05,w^\ast_{ij}+\sigma_{ij}\varepsilon_{ij})\}$, $\varepsilon_{ij}\sim N(0,1)$, and the TFN is $(\max(0,m_{ij}-\kappa\sigma_{ij}),m_{ij},\min(1,m_{ij}+\kappa\sigma_{ij}))$. The support contains the latent strength when $|\varepsilon_{ij}|\le\kappa$ (up to truncation), that is with probability about $0.68$, $0.95$ and $0.997$ for $\kappa=1,2,3$. Crossing $n$, $p$ and $\kappa$ gives twelve scenarios with $100$ replicates each (Table~\ref{tab:design}).

We consider four in-centrality indices: in-strength, in-closeness with the minimum t-norm (best paths, as in \cite{porreca2025}), in-closeness with the product t-norm, both without restriction on path length, and in-Katz centrality with $\beta=0.9/\rho(A)$, where $A$ is the binary adjacency matrix of the observed ties. Since all weights lie in $[0,1]$, $W\le A$ entrywise for every network with the observed tie pattern, so the series converges for every compatible network and for the latent one; the choice uses only observed information, as in the application.

\begin{table}[htbp]
\centering
\caption{Simulation design.}\label{tab:design}
\small
\begin{tabular}{ll}
\toprule
Quantity & Value\\
\midrule
Actors $n$; tie probability $p$ & 30, 60; 0.10, 0.30\\
Receiver / sender / tie effect SD (logit) & 1.0 / 0.5 / 0.5\\
Share of low-reliability ties; noise SD & 0.30; 0.05 / 0.20\\
Spread multiplier $\kappa$ & 1, 2, 3\\
$\alpha$ grid step; Monte Carlo draws in $\W_0$ & 0.05; $B=50$, $500$\\
Katz parameter & $\beta=0.9/\rho(A)$\\
Replicates per scenario & 100\\
\bottomrule
\end{tabular}
\end{table}

\subsection{Competing methods}\label{sec:competitors}

We compare the exact $\alpha$-cuts with two approximations: the triangle on the endpoints $(c(L),c(M),c(R))$, ranked by its centre of gravity, which reproduces the computation of \cite{porreca2025} for strength and coincides with it for the other indices when the CoG-based selections agree with the endpoint-wise ones (Section~\ref{sec:properties}), and a Monte Carlo inner approximation of the $0$-cut, given by the minimum and maximum of $c(W)$ over $B$ networks drawn uniformly in $\W_0$, with $B=50$ and $B=500$. For rankings we also report the ordering of the cores $c(M)$.

\subsection{Evaluation criteria}\label{sec:criteria}

For each index we record: the proportion of actors whose latent centrality $c_i(W^\ast)$ lies in the exact $0$-cut and in the Monte Carlo inner $0$-cut; the ratio between the width of the Monte Carlo and of the exact $0$-cut; the error of the triangular approximation at $\alpha=0.5$, i.e.\ the average absolute difference between its endpoints and the exact ones, divided by the width of the exact $0$-cut (Fig.~\ref{fig:tri} shows the two membership functions for one actor of a simulated network); the proportion of pairs of actors ordered differently by the CoG of the triangular approximation and by the latent centralities, over all pairs and over the pairs that are not certified at $\alpha=0$; the proportion of pairs with an ordering certified at $\alpha=0$ (strictly separated $0$-cuts, hence $N=1$) and at $\alpha=0.5$ (strictly separated $0.5$-cuts, hence $N\ge0.5$), and the proportion of these orderings that are wrong with respect to the latent centralities, pooled over the replicates; whether the latent most central actor has $\mu_{\mathrm{top},m}\ge0.5$, the size of the corresponding $0.5$-cut and whether the CoG ranking identifies it. The largest violation of the exact bounds by the Monte Carlo draws checks Theorem~\ref{thm:exact} numerically. Proposition~\ref{prop:cover} guarantees coverage only for the networks whose ties all lie in the supports, and this event is rare even for $\kappa=3$, since a network with $n=60$ and $p=0.30$ has about $1060$ ties. We therefore also report the proportion of simulated networks entirely contained in $\W_0$; coverage of the latent centralities by the exact cuts is an empirical property of the indices, which aggregate many ties, rather than a consequence of the proposition.

\subsection{Results}\label{sec:simresults}

\paragraph{Exactness} Over the $1200$ simulated networks, no Monte Carlo draw, with $B=50$ or $B=500$, produced a centrality outside the exact $0$-cut.

\begin{figure}[htbp]
\centering
\rfigure[width=\textwidth]{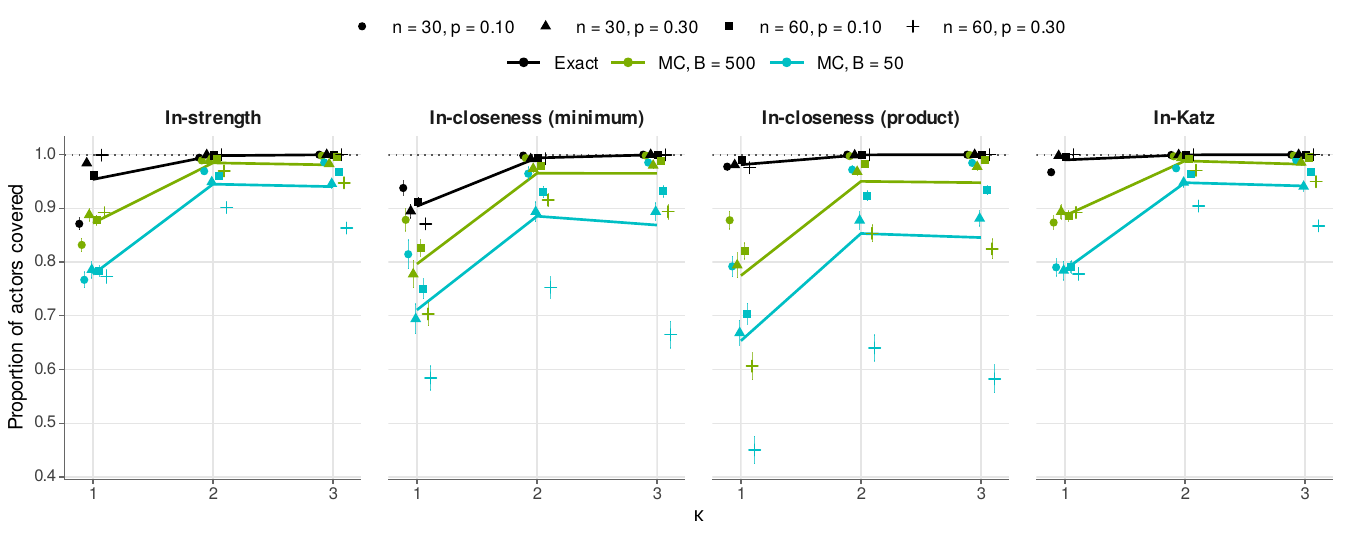}
\caption{Do the cuts contain the true centrality? Proportion of actors whose latent centrality lies in the exact $0$-cut and in the Monte Carlo inner approximations of the $0$-cut with $B=50$ and $B=500$ draws, by spread of the supports $\kappa$ (horizontal axis) and index (panels). Points: the four $(n,p)$ settings, with $\pm2$ Monte Carlo standard errors computed from the network-level proportions of the $100$ replicates; lines: mean over the settings; dotted line: the ideal value one. The exact cuts can miss the latent centrality only when some latent ties fall outside the supports, which is frequent for $\kappa=1$; the distance between the exact and the Monte Carlo lines is the part of the latent values that Monte Carlo misses.}\label{fig:cover}
\end{figure}

\paragraph{Coverage of the latent centralities} With $\kappa=3$, $99.8\%$ of the latent ties lay in the supports, but only $51.5\%$ of the networks lay entirely in the support box, between $9\%$ and $91\%$ depending on $n$ and $p$; with $\kappa=2$ the proportion was $1.5\%$ and with $\kappa=1$ it was zero (Table~\ref{tab:cover}). Nevertheless, with $\kappa=3$ the exact $0$-cuts covered the latent centrality of every actor for in-strength, closeness with the product t-norm and Katz centrality, and of all but $0.02\%$ of the actors for closeness with the minimum (Fig.~\ref{fig:cover}), because an error on a single tie changes an index that aggregates many ties only slightly. The informative case is $\kappa=1$, where only $70\%$ of the latent ties lie in the supports: the coverage of the exact cuts was between $0.871$ and $0.999$ for in-strength and closeness with the minimum and above $0.967$ for the other two indices, because errors on single ties partly offset each other in the indices. The Monte Carlo inner approximation recovered $17$--$77\%$ of the exact width with $B=50$ and $23$--$88\%$ with $B=500$, with the smallest fractions for Katz centrality and for closeness with the product t-norm. Its coverage was correspondingly lower: for $\kappa=1$ between $0.450$ and $0.815$ with $B=50$ and between $0.606$ and $0.894$ with $B=500$; for $\kappa\ge2$ between $0.583$ and $0.990$ and between $0.825$ and $0.999$. Increasing the number of draws tenfold reduces but does not remove the gap, because uniform draws in $\W_0$ rarely approach its corners, where the bounds of monotone indices lie. In Fig.~\ref{fig:cover} this appears as the distance between the line of the exact cuts, close to one, and the lower lines of the Monte Carlo cuts.

\begin{figure}[htbp]
\centering
\rfigure[width=\textwidth]{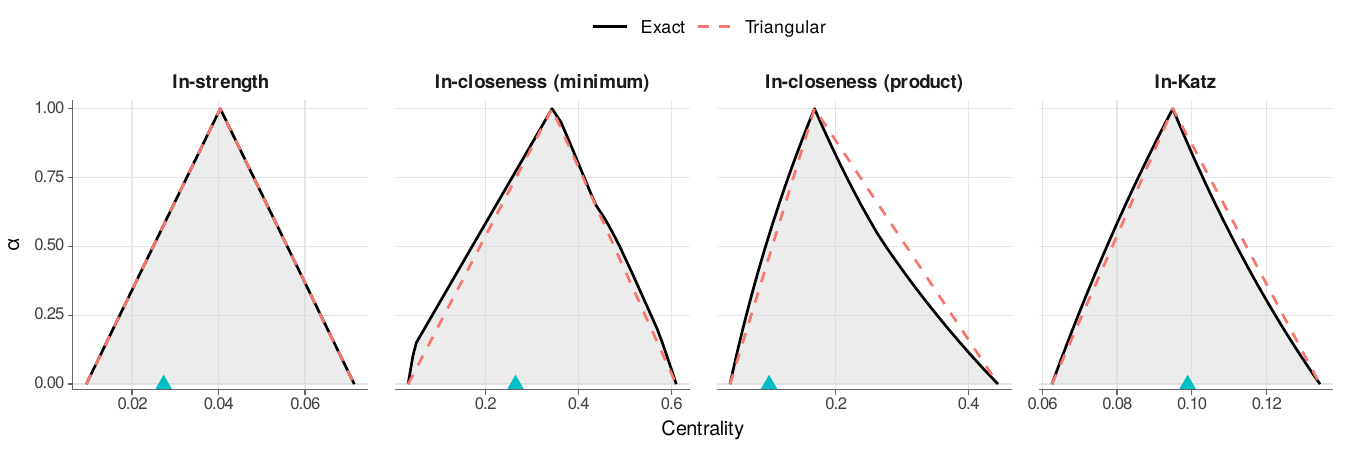}
\caption{How far is the triangular approximation from the exact fuzzy centrality? Exact membership function (solid line, shaded) and triangle on the endpoints (dashed) of the fuzzy centrality in a simulated network ($n=30$, $p=0.10$, $\kappa=2$); each panel shows, for one index, the actor with the widest $0$-cut, which may differ across panels. The triangle on the horizontal axis marks the latent centrality of that actor. At height $\alpha$ the horizontal width of a curve is the $\alpha$-cut, i.e.\ the range of values compatible with the ties at that level: the base is the support and the top is the core. The two curves always share base and top; where they separate, the triangle misstates the range at that level. Ideally they coincide, as they do for in-strength.}\label{fig:tri}
\end{figure}

\begin{figure}[htbp]
\centering
\rfigure[width=\textwidth]{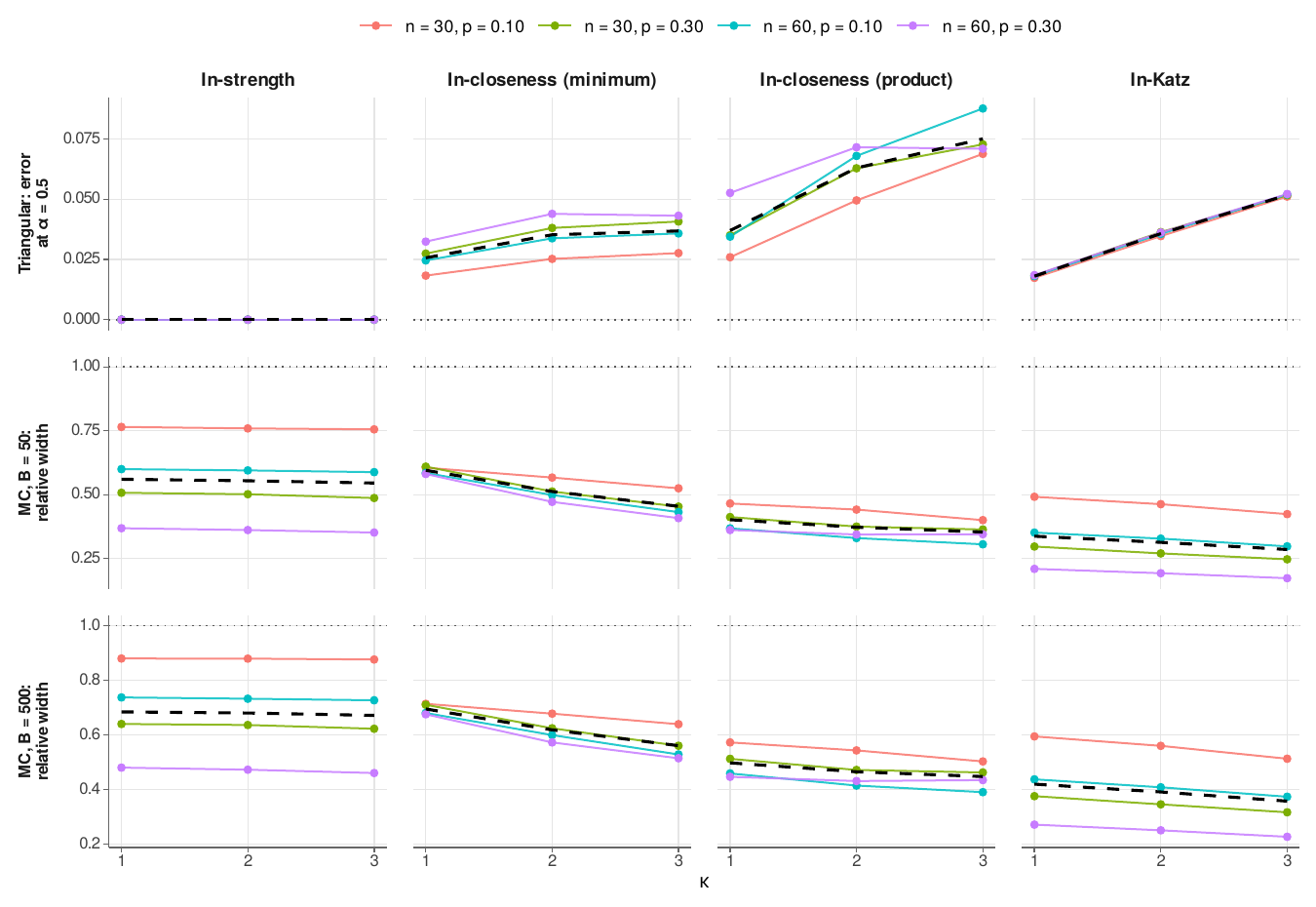}
\caption{How large are the errors of the approximations? Top row: distance of the triangle on the endpoints from the exact $\alpha$-cut at $\alpha=0.5$, relative to the width of the exact $0$-cut (ideal value zero); a value of $0.05$ means that the endpoints of the triangle are on average $5\%$ of the support width away from the exact ones. Other rows: width of the Monte Carlo inner $0$-cut relative to the exact width, with $B=50$ and $B=500$ draws (ideal value one); a value of $0.6$ means that Monte Carlo recovers $60\%$ of the range. Horizontal axis: spread of the supports $\kappa$; coloured lines: $(n,p)$ settings; dashed line: mean over the settings; dotted line: ideal value.}\label{fig:approx}
\end{figure}

\paragraph{Triangular approximation} For in-strength the triangular approximation coincided with the exact cuts (relative error below $10^{-15}$), as stated by Corollary~\ref{cor:tri}. For the nonlinear indices the error at $\alpha=0.5$ ranged from $2$ to $4\%$ of the width of the $0$-cut for closeness with the minimum, from $3$ to $9\%$ for closeness with the product and from $2$ to $5\%$ for Katz centrality (Fig.~\ref{fig:approx}). The error for Katz centrality depends on $\beta$: with $\beta=0.9/\rho(A)$ the attenuation is stronger than with a bound based on the actual weights, and the index is closer to linear. Fig.~\ref{fig:tri} illustrates the difference on one actor: for in-strength the exact curve and the triangle coincide, whereas for the other indices they share the base and the top but the exact curve is asymmetric, with concave or convex sides, so that the triangle misstates the cuts at intermediate levels. In Fig.~\ref{fig:approx} the error of the triangle (top row) is zero for in-strength and largest for closeness with the product t-norm, while the Monte Carlo widths (other rows) remain well below the ideal value one.

\begin{figure}[htbp]
\centering
\rfigure[width=\textwidth]{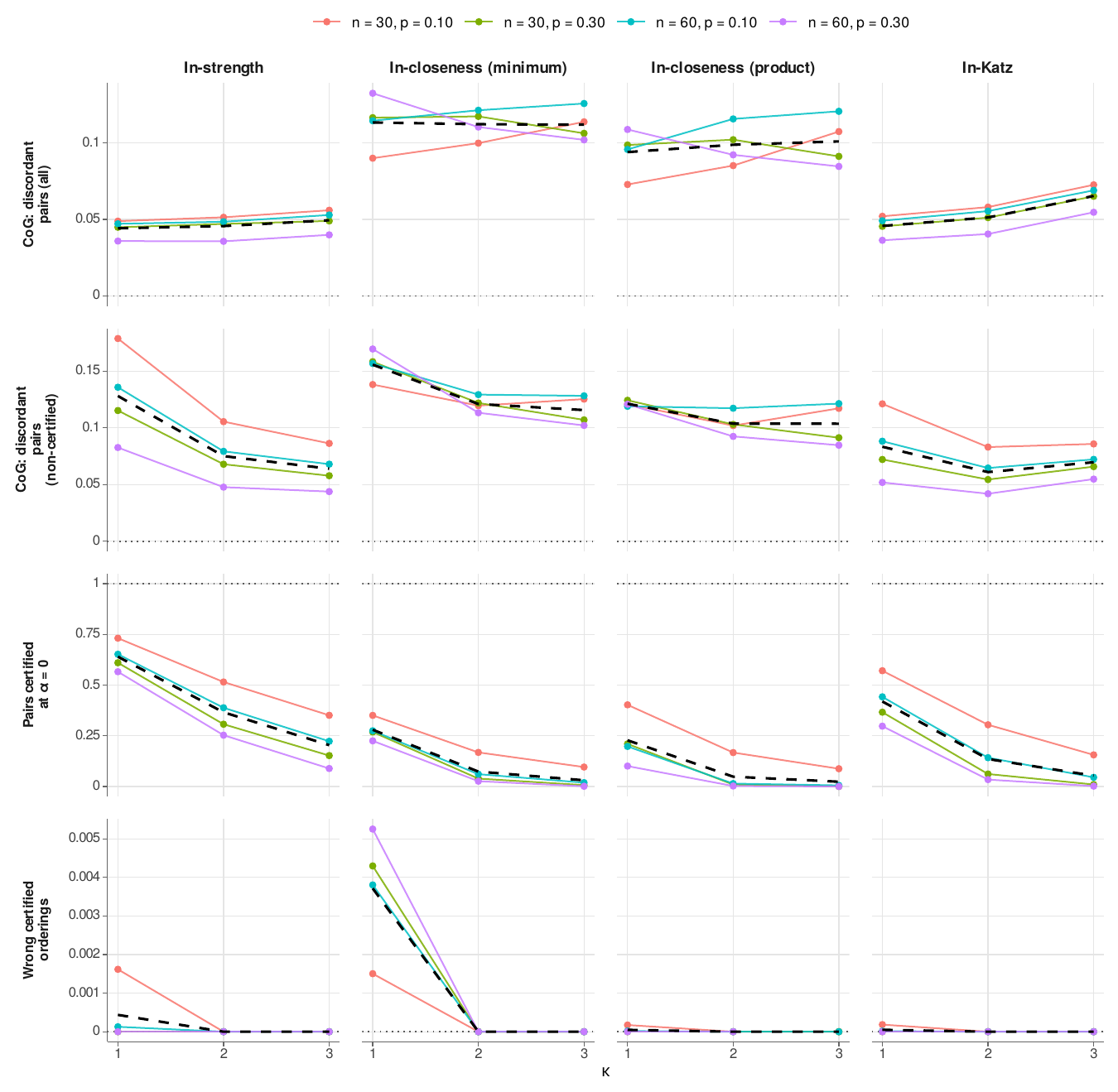}
\caption{How reliable are the orderings of actors? Rows: (1) proportion of pairs of actors ordered wrongly by the CoG of the triangular approximation, over all pairs and (2) over the pairs that are not certified; (3) proportion of pairs whose ordering is certified (strictly separated $0$-cuts); (4) proportion of wrong orderings among the certified pairs, pooled over replicates; such errors can occur only when some latent ties fall outside the supports. Columns: indices; horizontal axis: spread of the supports $\kappa$. Coloured lines: $(n,p)$ settings; dashed line: mean over the settings; dotted line: zero for the error rates (rows 1, 2, 4) and one for the proportion of certified pairs (row 3), the latter attainable only if the ties were almost crisp. A useful procedure certifies as many pairs as the vagueness of the ties allows (row 3) with almost no wrong certified orderings (row 4); the comparison of rows 1 and 2 shows that the errors of the CoG concentrate on the pairs that cannot be certified.}\label{fig:rank}
\end{figure}

\paragraph{Rankings} The CoG of the triangular approximation ordered wrongly between $3.6$ and $5.6\%$ of the pairs of actors for in-strength, between $7$ and $13\%$ for the closeness indices and between $3.6$ and $7.3\%$ for Katz centrality (Table~\ref{tab:rank}, Fig.~\ref{fig:rank}); the ordering of the cores had similar error rates. The CoG identified the latent most central actor in $78$--$89\%$ of the replicates for in-strength and Katz centrality and in $54$--$76\%$ for the closeness indices. Fig.~\ref{fig:rank} summarizes the comparison: the CoG errs on a few percent of all pairs (first row) but on more of the pairs that cannot be certified (second row); the proportion of certified pairs falls as the supports widen, faster for the path-based indices (third row); and certified orderings are wrong only for $\kappa=1$, and rarely (fourth row).

By Remark~\ref{rem:cog}, the CoG agrees with every certified ordering, so the two cannot be compared by their error rates on the same pairs; what certification adds is the separation of reliable from undecided pairs. Pooling the replicates, the proportion of wrong orderings among the pairs certified at $\alpha=0$ was at most $0.5\%$ for $\kappa=1$, when about $30\%$ of the latent ties lie outside the supports, and zero for $\kappa\ge2$; among those certified at $\alpha=0.5$ it was at most $1.1\%$ for in-strength, $2.9\%$ for closeness with the minimum, $0.5\%$ for closeness with the product and $0.4\%$ for Katz centrality. Among the pairs that could not be certified, the CoG ordered wrongly between $4.4$ and $17.9\%$ of the pairs for in-strength, between $8.5$ and $17.0\%$ for the closeness indices and between $4.2$ and $12.1\%$ for Katz centrality. The proportion of certified pairs depends on the index: for in-strength between $9$ and $73\%$ of the pairs were certified at $\alpha=0$ and between $43$ and $86\%$ at $\alpha=0.5$; for the other indices at most $57\%$ at $\alpha=0$ and between $5$ and $77\%$ at $\alpha=0.5$, decreasing as the spreads, $n$ and $p$ increase. The $0.5$-cut of the fuzzy set of the most central actor contained the latent top actor in $98$--$100\%$ of the replicates. For in-strength, where Proposition~\ref{prop:rank} makes this set exact, it contained on average $1.8$--$8.9$ actors; for the other indices the conservative marginal bound was less informative, with $3$ to $52$ actors.

Part of these results follows from the theory: exactness is implied by Theorem~\ref{thm:exact}, and the coverage of the exact cuts is guaranteed whenever the latent network lies in the support box. The simulation adds evidence on the distance of the approximations from the exact cuts, on the proportion of orderings that can be certified, and on the behaviour of certification when part of the latent ties fall outside the supports.

\begin{table}[htbp]
\centering
\caption{Coverage and approximation, by index and $\kappa$: proportion of latent ties inside the supports and of networks entirely inside the support box; coverage of the latent centralities by the exact $0$-cuts and by the Monte Carlo inner $0$-cuts ($B=50$, $500$); width of the Monte Carlo $0$-cuts relative to the exact width; error of the triangular approximation at $\alpha=0.5$ relative to the width of the exact $0$-cut. Means over the four combinations of $n$ and $p$ (100 replicates each).}\label{tab:cover}
\resizebox{\textwidth}{!}{%
\begin{tabular}{llrrrrrrrr}
\toprule
& & & & \multicolumn{3}{c}{Coverage of latent centrality} & \multicolumn{2}{c}{Relative width} & \\
\cmidrule(lr){5-7}\cmidrule(lr){8-9}
Index & $\kappa$ & Ties in supp. & Networks in box & Exact & MC$_{50}$ & MC$_{500}$ & MC$_{50}$ & MC$_{500}$ & Tri.\ error \\
\midrule
In-strength & 1 & 0.701 & 0.000 & 0.954 & 0.777 & 0.873 & 0.560 & 0.685 & 0.000 \\
 & 2 & 0.962 & 0.015 & 0.998 & 0.945 & 0.985 & 0.554 & 0.680 & 0.000 \\
 & 3 & 0.998 & 0.515 & 1.000 & 0.941 & 0.981 & 0.546 & 0.672 & 0.000 \\
\addlinespace
In-closeness (minimum) & 1 & 0.701 & 0.000 & 0.904 & 0.711 & 0.797 & 0.595 & 0.695 & 0.026 \\
 & 2 & 0.962 & 0.015 & 0.994 & 0.885 & 0.965 & 0.513 & 0.619 & 0.035 \\
 & 3 & 0.998 & 0.515 & 1.000 & 0.869 & 0.965 & 0.455 & 0.561 & 0.037 \\
\addlinespace
In-closeness (product) & 1 & 0.701 & 0.000 & 0.981 & 0.654 & 0.775 & 0.402 & 0.498 & 0.037 \\
 & 2 & 0.962 & 0.015 & 1.000 & 0.853 & 0.950 & 0.373 & 0.466 & 0.063 \\
 & 3 & 0.998 & 0.515 & 1.000 & 0.846 & 0.948 & 0.354 & 0.448 & 0.075 \\
\addlinespace
In-Katz & 1 & 0.701 & 0.000 & 0.990 & 0.786 & 0.886 & 0.337 & 0.420 & 0.018 \\
 & 2 & 0.962 & 0.015 & 1.000 & 0.948 & 0.988 & 0.313 & 0.392 & 0.036 \\
 & 3 & 0.998 & 0.515 & 1.000 & 0.942 & 0.982 & 0.285 & 0.358 & 0.052 \\
\bottomrule
\end{tabular}%
}
\end{table}

\begin{table}[htbp]
\centering
\caption{Rankings, by index and $\kappa$. CoG, Core: proportion of discordant pairs for the CoG and for the core orderings; CoG n.c.: discordance of the CoG among the pairs that are not certified at $\alpha=0$; Cert., Wrong: proportion of pairs certified at $\alpha=0$ (first pair of columns) and at $\alpha=0.5$ (second pair), and proportion of wrong orderings among them, pooled over replicates; Top CoG: proportion of replicates in which the CoG identifies the latent top actor; Top in set: proportion in which the latent top actor belongs to the $0.5$-cut of $\mu_{\mathrm{top},m}$; Set size: mean size of that cut. Means over the four combinations of $n$ and $p$.}\label{tab:rank}
\resizebox{\textwidth}{!}{%
\begin{tabular}{llrrrrrrrrrr}
\toprule
& & \multicolumn{3}{c}{Discordance} & \multicolumn{2}{c}{$\alpha=0$} & \multicolumn{2}{c}{$\alpha=0.5$} & \multicolumn{3}{c}{Most central actor} \\
\cmidrule(lr){3-5}\cmidrule(lr){6-7}\cmidrule(lr){8-9}\cmidrule(lr){10-12}
Index & $\kappa$ & CoG & CoG n.c. & Core & Cert. & Wrong & Cert. & Wrong & Top CoG & Top in set & Set size \\
\midrule
In-strength & 1 & 0.044 & 0.128 & 0.046 & 0.640 & 0.0002 & 0.815 & 0.0035 & 0.85 & 0.99 & 2.0 \\
 & 2 & 0.046 & 0.075 & 0.047 & 0.366 & 0.0000 & 0.650 & 0.0004 & 0.84 & 1.00 & 3.9 \\
 & 3 & 0.049 & 0.064 & 0.048 & 0.204 & 0.0000 & 0.522 & 0.0001 & 0.82 & 1.00 & 5.9 \\
\addlinespace
In-closeness (minimum) & 1 & 0.113 & 0.156 & 0.122 & 0.280 & 0.0042 & 0.530 & 0.0251 & 0.62 & 1.00 & 18.5 \\
 & 2 & 0.112 & 0.121 & 0.127 & 0.073 & 0.0000 & 0.277 & 0.0049 & 0.63 & 1.00 & 30.9 \\
 & 3 & 0.112 & 0.116 & 0.125 & 0.030 & 0.0000 & 0.145 & 0.0005 & 0.64 & 1.00 & 37.5 \\
\addlinespace
In-closeness (product) & 1 & 0.094 & 0.121 & 0.096 & 0.228 & 0.0001 & 0.530 & 0.0039 & 0.61 & 1.00 & 12.2 \\
 & 2 & 0.099 & 0.104 & 0.100 & 0.048 & 0.0000 & 0.252 & 0.0001 & 0.67 & 1.00 & 24.4 \\
 & 3 & 0.101 & 0.104 & 0.098 & 0.023 & 0.0000 & 0.119 & 0.0000 & 0.70 & 1.00 & 33.3 \\
\addlinespace
In-Katz & 1 & 0.046 & 0.083 & 0.047 & 0.419 & 0.0000 & 0.685 & 0.0009 & 0.87 & 1.00 & 4.3 \\
 & 2 & 0.051 & 0.061 & 0.049 & 0.135 & 0.0000 & 0.434 & 0.0001 & 0.84 & 1.00 & 10.7 \\
 & 3 & 0.065 & 0.070 & 0.049 & 0.053 & 0.0000 & 0.272 & 0.0000 & 0.82 & 1.00 & 18.5 \\
\bottomrule
\end{tabular}%
}
\end{table}

\section{Real data application}\label{sec:real}

\subsection{Data}\label{sec:data}

The data were collected with a web questionnaire among the professors of two departments of the University ``G.\ d'Annunzio'' of Chieti-Pescara, Italy: the Department of Economic Studies (department A), whose network is the one analysed in \cite{porreca2025}, and the Department of Medical, Oral and Biotechnological Sciences (department B). Following the Dynamic Fuzzy Rating Tracker of \cite{calcagni2014}, each respondent rated the collaboration with colleagues by moving the mouse on a semicircular five-point scale, and the trajectory of the pointer was recorded until the final click \cite{porreca2025}. The five points of the scale are Never, Seldom, Occasionally, Often and Constantly, coded $1$ to $5$. Each rating is the TFN (minimum, final position, maximum) of the trajectory on $[1,5]$, mapped to $[0,1]$ by $x\mapsto(x-1)/4$, so that Never corresponds to the absence of collaboration. Not all members responded and respondents did not rate every colleague; pairs without a rating are null ties, and so are the ratings whose trajectory could not be reconstructed because the recorded positions were incomplete ($52$ of $275$ ratings in department A and $61$ of $316$ in department B); later ratings of the same colleague replace earlier ones, and actors with no ties are excluded. The two networks contain $51$ and $55$ actors with at least one tie of positive support, of whom $24$ and $28$ responded. Only respondents send ties, so every actor is rated by the same set of potential raters, the respondents, and paths and walks can pass only through respondents: the in-centralities describe the network of the ratings given by the respondents, in which non-respondents enter as rated actors.

\subsection{Statistical analysis}\label{sec:realanalysis}

For each department we compute the exact fuzzy in-strength, in-closeness with the minimum and with the product t-norm, without restriction on path length, and in-Katz centrality with $\beta=0.9/\rho(A)$, on the grid $\alpha\in\{0,0.05,\dots,1\}$. We compute the matrices $\Pi_m$ and $N_m$, the fuzzy set of the most central actor and the number of certified orderings, and we compare the CoG ranking of the triangular approximation with the ranking of the cores. For in-strength the suprema in \eqref{eq:marg} are interpolated, which is exact; for the other indices they are located by bisection (Algorithm~\ref{alg:exact}).

\subsection{Results}\label{sec:realresults}

\begin{figure}[htbp]
\centering
\rfigure[width=0.9\textwidth]{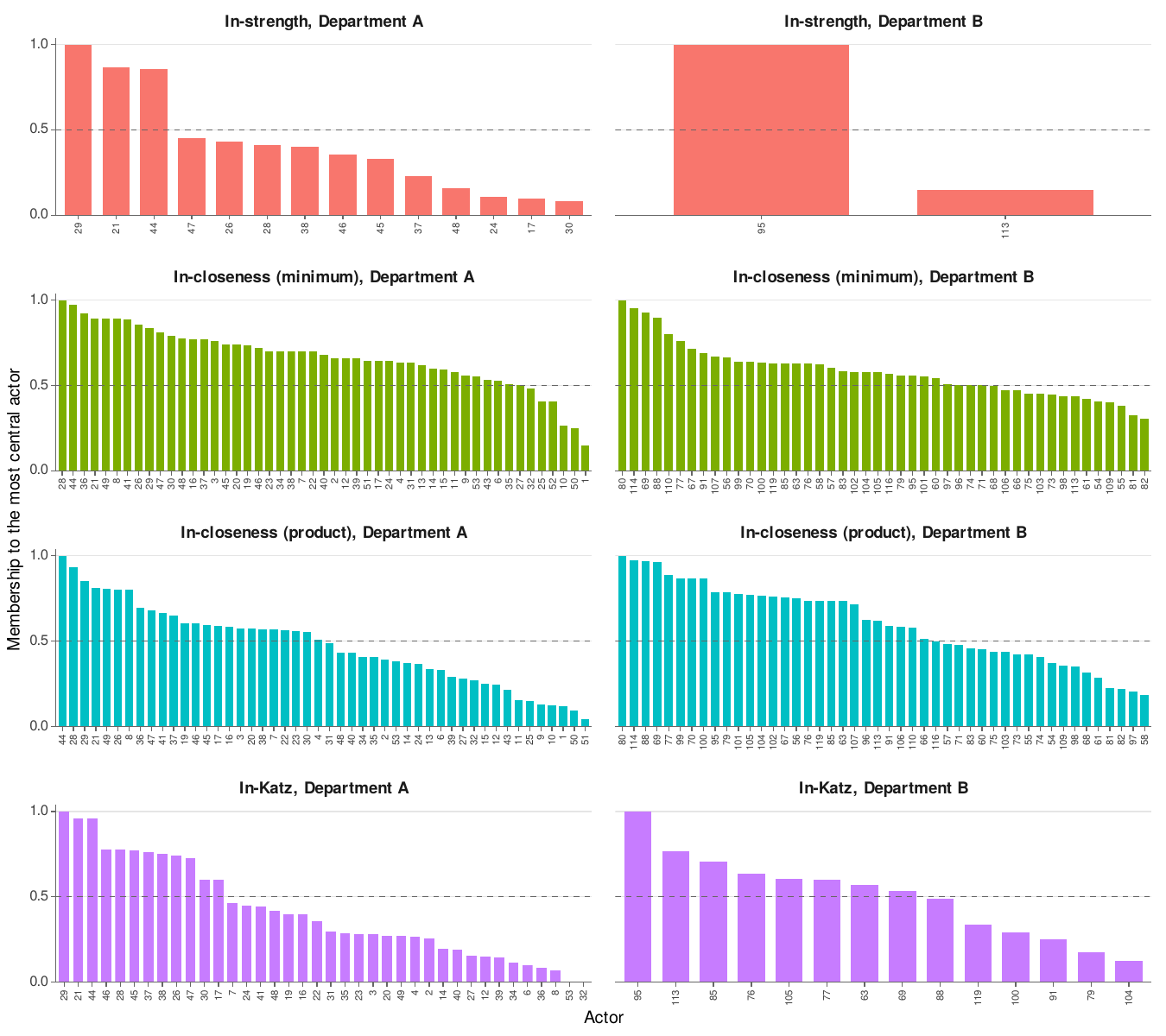}
\caption{Which actors can be excluded from being the most central? Membership of each actor to the fuzzy set of the most central actor, by index (rows) and department (columns); only actors with positive membership are shown. For in-strength the membership is exact: a value $\mu$ means that the actor is the most central in some network compatible with the ties at every level up to $\mu$, and a value close to zero that it can be the most central only if the ties take values far from their cores. For the other indices the memberships are upper bounds from the marginal comparison: a low value excludes the actor, whereas a high value does not show that some compatible network makes it the most central. The dashed line marks $0.5$, and the actors above it form the $0.5$-cut discussed in the text. If the data identified the most central actor, a single bar would reach one and no other actor would appear.}\label{fig:rd_top}
\end{figure}

\begin{figure}[htbp]
\centering
\rfigure[width=0.9\textwidth]{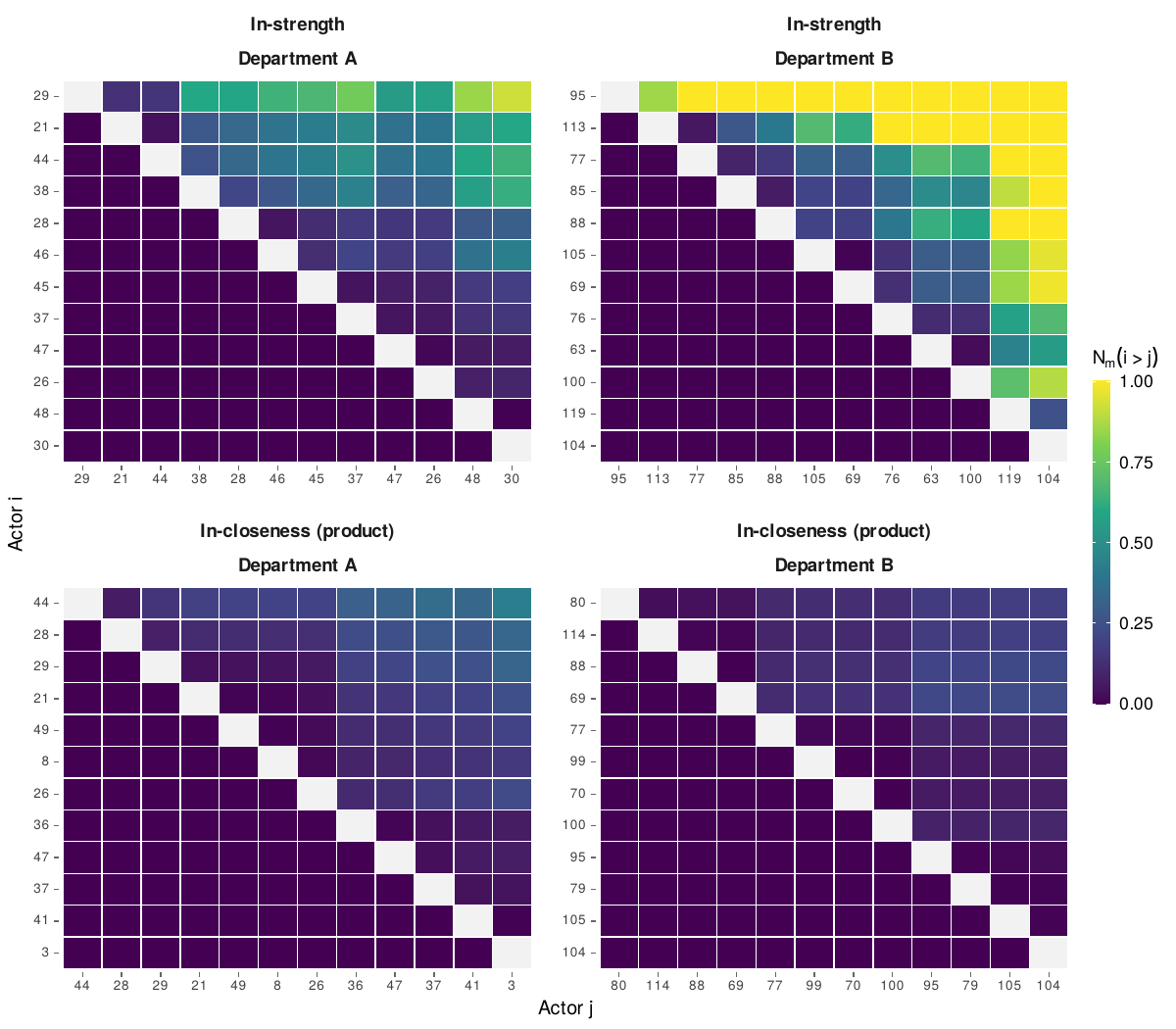}
\caption{How certain is it that one actor is more central than another? Each cell gives the necessity $N_m(i\succ j)$ that the actor in the row is more central than the actor in the column, for the actors with the highest cores, sorted by core from the top row and from the leftmost column; in-strength (exact, top) and in-closeness with the product t-norm (lower bound, bottom). A value $N_m$ means that the ordering holds in every network compatible with the ties at all levels above $1-N_m$, so yellow cells ($N_m$ close to one) mark orderings that can be reversed only at the lowest levels; $N_m=1$ alone does not certify an ordering, which requires strictly separated $0$-cuts. For in-strength $N_m$ is exact, and dark cells above the diagonal are orderings by core that the vagueness of the ties leaves open; for in-closeness $N_m$ is a lower bound, and dark cells mean only that the marginal comparison does not establish the ordering. If the data determined the ranking by core, every cell above the diagonal would be yellow.}\label{fig:rd_nec}
\end{figure}

For in-strength, $42\%$ of the pairs in department A and $68\%$ in department B have an ordering certified at $\alpha=0$, and $68\%$ and $84\%$ at $\alpha=0.5$ (Table~\ref{tab:rd}); for this index the comparison is exact (Proposition~\ref{prop:rank}). Taking the suprema in \eqref{eq:marg} on the grid instead of interpolating would have declared $N_m=1$ for $31$ further pairs in each department whose $0$-cuts are not separated. In department B a single actor is the most central by in-strength with membership one (actor 95), and the only other actor with positive membership has $\mu_{\mathrm{top}}=0.15$; in department A the $0.5$-cut contains three actors, 29, 21 and 44, with memberships $1$, $0.87$ and $0.85$, and eleven further actors have memberships between $0.08$ and $0.45$ (Fig.~\ref{fig:rd_top}). The same three actors have the highest fuzzy in-degree in \cite{porreca2025}. The possibilistic comparison adds the degree to which their ordering is supported: the necessity matrices (Fig.~\ref{fig:rd_nec}) show that the ordering among the three is not certified, while each of them is certified to be more central than $33$ to $37$ of the other $50$ actors.

For the closeness and Katz indices fewer orderings are certified: between $3$ and $43\%$ of the pairs at $\alpha=0$ and between $7$ and $68\%$ at $\alpha=0.5$, and the $0.5$-cuts of the fuzzy set of the most central actor contain between $8$ and $43$ actors. For these indices $N_m$ is a lower bound on necessity and $\mu_{\mathrm{top},m}$ an upper bound, so the figures understate how much the data discriminate; in the simulation the marginal bounds were often wide (Table~\ref{tab:rank}).

\begin{figure}[htbp]
\centering
\rfigure[width=\textwidth]{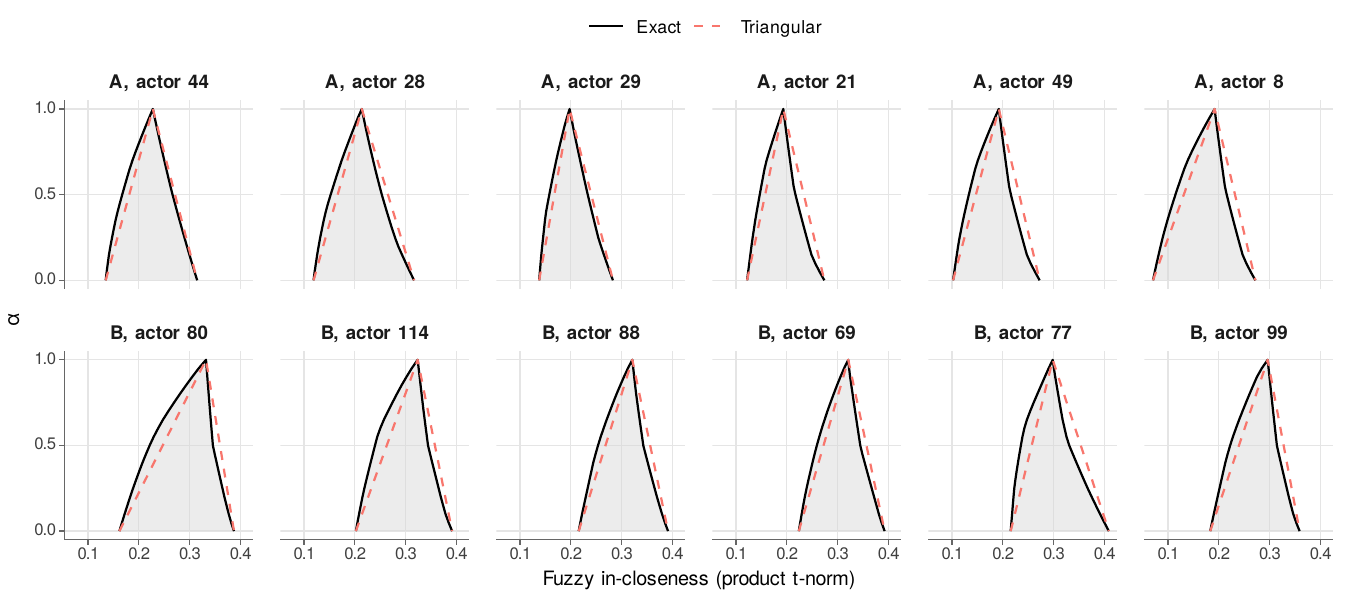}
\caption{What does an exact fuzzy centrality look like in the data? Exact membership function (solid line, shaded) and triangle on the endpoints (dashed) of the fuzzy in-closeness with the product t-norm of the six actors with the highest cores in each department, one actor per panel, with a common horizontal axis within each department; the curves are read as in Figure~\ref{fig:tri}. Where the dashed line lies outside the shaded area the triangle overstates the range of compatible values, where it lies inside it understates it. The orderings among these actors are quantified in Figure~\ref{fig:rd_nec}.}\label{fig:rd_cuts}
\end{figure}

\begin{figure}[htbp]
\centering
\rfigure[width=\textwidth]{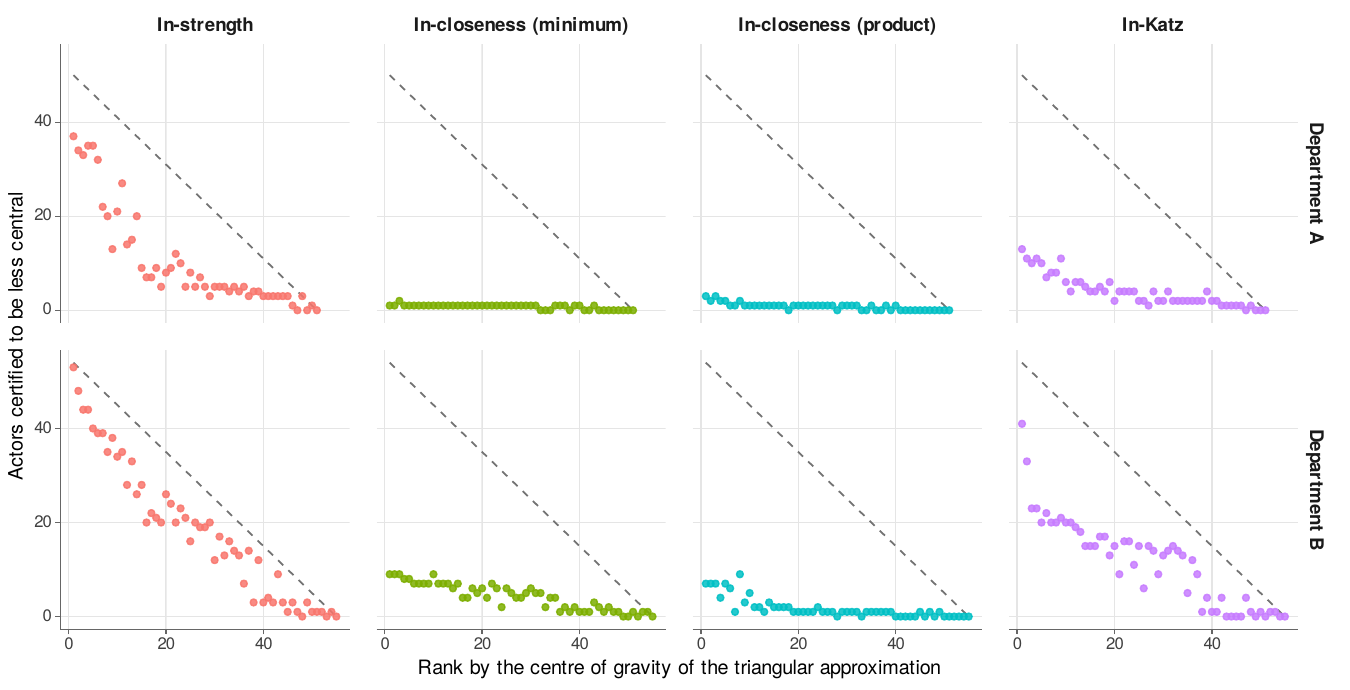}
\caption{How much of the CoG ranking is supported by the data? Each point is an actor: rank by the CoG of the triangular approximation (horizontal axis, $1$ = most central) against the number of other actors it is certified to be more central than, i.e.\ whose $0$-cut lies entirely below its own (vertical axis). The dashed line is the maximum, reached when every ordering is certified and the actor ranked $r$ dominates all the $n-r$ actors below it. By Remark~\ref{rem:cog} the certified dominated actors are all ranked below by the CoG, so the vertical distance of a point from the dashed line is the number of actors ranked below it whose ordering with it is not certified.}\label{fig:rd_cog}
\end{figure}

The exact fuzzy closeness indices are visibly non-triangular (Fig.~\ref{fig:rd_cuts}): the exact curves of the leading actors are wider than the triangle on the left side and narrower on the right, so that at intermediate levels the triangle understates how low and overstates how high their closeness can be, and the curves of different actors, drawn on a common horizontal scale within each department, cover largely the same range of values, which is why few closeness orderings are certified. In the lower panels of Fig.~\ref{fig:rd_nec} almost all cells are dark: even among the leading actors few closeness orderings are supported by the lower bound. The Spearman correlation between the CoG and the core rankings ranges from $0.910$ to $0.990$, except for closeness with the minimum t-norm in department B ($0.729$). In that case an actor ranked fifth by the core is ranked 49th by the CoG, because the left endpoint of its fuzzy closeness ($0.012$) is far below its core ($0.345$). Fig.~\ref{fig:rd_cog} relates the CoG rank of each actor to the number of actors it is certified to dominate. For in-strength the number decreases with the CoG rank, and the first-ranked actor of department B is certified to dominate 53 of the other 54 actors; for the closeness indices almost every actor is certified to dominate at most a few others, so that most of the CoG ranking is not supported by every compatible network, and Katz centrality lies in between.

\begin{table}[htbp]
\centering
\caption{Real networks: number of actors (respondents); proportion of pairs with an ordering certified at $\alpha=0$ and at $\alpha=0.5$ (Certified); number of ordered pairs with $N_m=1$ whose $0$-cuts are not strictly separated, with the suprema of Algorithm~\ref{alg:exact} (Alg.~1) and with suprema taken as the largest grid level satisfying the condition (Grid); Spearman correlation between the CoG and core rankings; size of the $0.5$- and $1$-cuts of the fuzzy set of the most central actor; mean width of the $0$-cuts.}\label{tab:rd}
\resizebox{\textwidth}{!}{%
\begin{tabular}{llrrrrrrrrr}
\toprule
& & & \multicolumn{2}{c}{Certified} & \multicolumn{2}{c}{$N_m=1$, not separated} & & \multicolumn{2}{c}{Most central} & \\
\cmidrule(lr){4-5}\cmidrule(lr){6-7}\cmidrule(lr){9-10}
Dept. & Index & Actors (resp.) & $\alpha=0$ & $\alpha=0.5$ & Alg.~1 & Grid & Spearman & 0.5-cut & 1-cut & Width \\
\midrule
A & In-strength & 51 (24) & 0.419 & 0.675 & 0 & 31 & 0.975 & 3 & 1 & 0.027 \\
 & In-closeness (minimum) & 51 (24) & 0.030 & 0.068 & 0 & 4 & 0.910 & 43 & 1 & 0.144 \\
 & In-closeness (product) & 51 (24) & 0.032 & 0.256 & 0 & 10 & 0.925 & 24 & 1 & 0.152 \\
 & In-Katz & 51 (24) & 0.158 & 0.463 & 0 & 20 & 0.975 & 12 & 1 & 0.024 \\
\addlinespace
B & In-strength & 55 (28) & 0.680 & 0.844 & 0 & 31 & 0.990 & 1 & 1 & 0.022 \\
 & In-closeness (minimum) & 55 (28) & 0.155 & 0.304 & 0 & 24 & 0.729 & 32 & 1 & 0.127 \\
 & In-closeness (product) & 55 (28) & 0.064 & 0.308 & 0 & 18 & 0.932 & 27 & 1 & 0.191 \\
 & In-Katz & 55 (28) & 0.426 & 0.678 & 0 & 38 & 0.988 & 8 & 1 & 0.015 \\
\bottomrule
\end{tabular}%
}
\end{table}

\section{Discussion and conclusions}\label{sec:disc}

This paper shows that the fuzzy centralities of a directed fuzzy social network can be computed exactly, without ranking devices or approximations, for every index that is continuous and monotone in the tie weights. The underlying property of the extension principle is known; the contribution lies in identifying the centrality indices to which it applies, which include the degree and closeness indices of \cite{porreca2025}, closeness based on other t-norms, Katz centrality and the spectral radius, in showing that betweenness and eigenvector centrality are excluded, and in the possibilistic comparison of actors that the exact cuts make possible. The computation requires two crisp evaluations per level of $\alpha$. Monte Carlo exploration of the compatible networks recovers only part of the cuts even with $500$ draws. The triangle on the endpoints is exact for strength, and for the nonlinear indices its error at intermediate levels reached $9\%$ of the width of the support; the CoG-based computations of \cite{porreca2025} for unequally weighted ordered averages and for closeness may differ from the extension even at the support and at the core.

The possibilistic comparison replaces a single ranking by statements with a degree of necessity. Two points of the comparison need care. First, a necessity equal to one does not guarantee a strict ordering on the whole support, because the $0$-cuts may touch; certification requires strictly separated cuts. Second, the suprema that define possibility and necessity must not be taken on the grid of $\alpha$, which overestimates necessity; for in-strength this would have given necessity one to $31$ additional pairs in each department whose $0$-cuts are not separated. Certified orderings were wrong for at most $0.5\%$ of the certified pairs in the simulation, even when about a third of the latent ties fell outside the supports. The CoG agrees with all of them, so the gain is not a lower error rate on the same pairs: it is the explicit separation of the orderings supported by every compatible network from the undecided ones, on which the errors of the CoG, up to $18\%$ of the pairs, were concentrated. Many pairs then remain undecided when the ties are vague; a crisp ranking does not report this.

Several limitations should be noted. First, the possibilistic comparison is exact only when the indices of different actors depend on disjoint ties, as for strength and for ordered weighted averages of the incoming or outgoing ties. For closeness and Katz centrality the marginal comparison gives bounds that, in our simulation and in the application, were often wide. Computing the joint quantities of Definition~\ref{def:poss} for these indices is an optimization over $\W_\alpha$ that we leave to future work. Second, betweenness and eigenvector centrality are not monotone, so their exact $\alpha$-cuts require global optimization. Third, the pairs that a respondent did not rate and the ratings with incomplete trajectories were treated as null ties, i.e.\ equated with the answer Never, which may understate the in-centralities of the non-respondents and of the actors rated by few colleagues; a vacuous fuzzy number on the whole scale would be an alternative representation of a missing rating. The certified orderings hold for the networks as coded, not for alternative codings of the missing ratings. Fourth, in the simulation the spreads of the supports were proportional to the true noise of each tie, so the reported vagueness was calibrated to the actual error; with real ratings, such as mouse trajectories, this calibration is not guaranteed, and coverage and certification may be less favourable when the spreads understate the error, as the case $\kappa=1$ suggests. Fifth, the extension principle treats the ties as non-interactive, which ignores possible dependence between the ratings given by the same respondent. Sixth, the Katz index depends on $\beta$, which we set from the observed tie pattern; other choices change the index and the shape of its fuzzy extension. Finally, the application involves two networks in which about half of the actors responded, one of which was analysed in \cite{porreca2025}; the in-centralities describe the ratings given by the respondents, and the results describe these networks only and do not validate the method.

\section*{Declaration of competing interest}
The authors declare that they have no known competing financial interests or personal relationships that could have appeared to influence the work reported in this paper.

\section*{CRediT authorship contribution statement}
\textbf{Annamaria Porreca:} Conceptualization, Data curation, Investigation, Writing -- original draft, Writing -- review \& editing. \textbf{Fabrizio Maturo:} Conceptualization, Methodology, Formal analysis, Software, Writing -- original draft, Writing -- review \& editing, Supervision.

\section*{Funding}
This research did not receive any specific grant from funding agencies in the public, commercial, or not-for-profit sectors.

\section*{Declaration of generative AI and AI-assisted technologies in the writing process}
The authors used generative AI tools to improve the English language, to assist in revising parts of the text, and to check bibliographic metadata. All content was critically reviewed, verified and edited by the authors, who take full responsibility for the publication.

\section*{Ethics statement}
The data were collected by A.~Porreca during her doctoral studies at the University ``G.\ d'Annunzio'' of Chieti-Pescara. Participation was voluntary, and all participants signed an informed consent form stating that their answers would be anonymised and used in her research activity and in the resulting publications. Actors are identified by numerical codes only, and no further personal information was collected. Approval by an ethics committee was not required for this study, an anonymous questionnaire among adult academic staff that collected no special categories of personal data, under the rules in force at the time of data collection.

\section*{Data and code availability}
The methods of this paper and the code that reproduces the simulation study and the real data application are implemented in the \textsf{R} package \textsf{FSNA} \cite{fsna2026}, which is in preparation and will be made publicly available; until then, the code is available from the corresponding author upon request. The questionnaire data are not publicly available, because the structure of the networks could allow the identification of the respondents even with numerical codes; they are available from the corresponding author upon reasonable request, within the terms of the informed consent.

\appendix
\section{Proofs}\label{app:proofs}

\begin{proof}[Proof of Theorem~\ref{thm:exact}]
Fix $i$ and $\alpha\in(0,1]$. The box $\W_\alpha$ is compact and connected and $c_i$ is continuous, so $c_i(\W_\alpha)$ is a compact interval, which equals $[\tilde c_i]_\alpha$ by \cite{nguyen1978}, since the TFNs have compact $\alpha$-cuts. If $c_i$ is non-decreasing in every tie, $c_i(W^L_\alpha)\le c_i(W)\le c_i(W^U_\alpha)$ for all $W\in\W_\alpha$, and the bounds are attained because $W^L_\alpha,W^U_\alpha\in\W_\alpha$. If $c_i$ is non-increasing in some ties, the same argument applies to the corners that take the opposite endpoint for those ties. For $\alpha=0$ the closure of the support is the closure of $\bigcup_{\alpha>0}c_i(\W_\alpha)$, and the result follows from the continuity of $\alpha\mapsto c_i(W^L_\alpha)$ and $\alpha\mapsto c_i(W^U_\alpha)$. The cuts are nested non-empty compact intervals and the $1$-cut is $\{c_i(M)\}$, so $\tilde c_i$ is a fuzzy number.
\end{proof}

\begin{proof}[Proof of Proposition~\ref{prop:class}]
(a) Sums with non-negative coefficients are continuous and non-decreasing. (b) Ordered weighted averages with non-negative weights are continuous and non-decreasing in each argument \cite{yager1988}. (c) The closure $C_T(k,i)$ is the maximum, over the finite set of directed simple paths from $k$ to $i$, of the $T$-product of their ties, because $T\le\min$ makes cycles useless; $T$ and $\max$ are continuous and non-decreasing, so $C_T(k,i)$ is too, and so are its sums. The restriction to paths with at most $s$ steps changes only the finite set of paths. (d) For $W\in\W_0$, $0\le W\le R$ entrywise, hence $\rho(W)\le\rho(R)$ \cite{horn2013} and $\rho(\beta W)<1$. Then $(I-\beta W)^{-1}-I=\sum_{k\ge1}\beta^kW^k$, whose entries are power series with non-negative coefficients in the entries of $W$, hence non-decreasing; they are rational functions of $W$ with non-vanishing denominator on $\W_0$, hence continuous. (e) The spectral radius of non-negative matrices is continuous and non-decreasing in each entry \cite{horn2013}.
\end{proof}

\begin{proof}[Proof of Corollary~\ref{cor:tri}]
By Theorem~\ref{thm:exact}, $[\tilde c_i]_0=[c_i(L),c_i(R)]$ and $[\tilde c_i]_1=\{c_i(M)\}$, which are the $0$- and $1$-cuts of $\tilde c_i^\triangle$. If $c_i$ is affine, $c_i(L+\alpha(M-L))=c_i(L)+\alpha(c_i(M)-c_i(L))$ and similarly for the upper endpoint, which are the $\alpha$-cuts of a TFN.
\end{proof}

\begin{proof}[Proof of Proposition~\ref{prop:cover}]
$W^\ast\in\W_\alpha$ implies $c_i(W^\ast)\in c_i(\W_\alpha)=[\tilde c_i]_\alpha$.
\end{proof}

\begin{proof}[Proof of Proposition~\ref{prop:rank}]
If $W\in\W_\alpha$ satisfies $c_i(W)\ge c_j(W)$, then $\overline c_i(\alpha)\ge c_i(W)\ge c_j(W)\ge\underline c_j(\alpha)$, so every $\alpha$ admissible in \eqref{eq:Pi} is admissible in \eqref{eq:marg}; hence $\Pi\le\Pi_m$ and, by \eqref{eq:N}, $N\ge N_m$; the argument for $\mu_{\mathrm{top}}$ is the same with all $j$ simultaneously. If $c_i$ and $c_j$ depend on disjoint sets of ties, the network that coincides with a maximizer of $c_i$ over $\W_\alpha$ on the ties of $c_i$ and with a minimizer of $c_j$ over $\W_\alpha$ on the ties of $c_j$ belongs to $\W_\alpha$, because $\W_\alpha$ is a product of intervals, and attains $c_i=\overline c_i(\alpha)$, $c_j=\underline c_j(\alpha)$, so the marginal condition implies the joint one. In-strengths of different actors depend on different columns of $W$ and out-strengths on different rows, and the same holds for ordered weighted averages of the incoming or of the outgoing ties; for $\mu_{\mathrm{top}}$, the network with upper endpoints in column $i$ and lower endpoints elsewhere attains all the bounds at once. Finally, if $\underline c_i(\alpha)>\overline c_j(\alpha)$, then $c_i(W)\ge\underline c_i(\alpha)>\overline c_j(\alpha)\ge c_j(W)$ for all $W\in\W_\alpha$, and the same holds for all $\alpha'\ge\alpha$ by nesting; hence no $\alpha'\ge\alpha$ is admissible for $\Pi(j\succeq i)$, $\Pi(j\succeq i)\le\alpha$ and $N(i\succ j)\ge1-\alpha$.
\end{proof}

\end{document}